# A new class of degenerate solutions to the Dirac equation with potential applications in plasma physics

Georgios N. Tsigaridas[1,*], Aristides I. Kechriniotis[2], Christos A. Tsonos[2] and Konstantinos K. Delibasis[3]

[1]Department of Physics, School of Applied Mathematical and Physical Sciences, National Technical University of Athens, GR-15772 Zografou Athens, Greece

[2]Department of Physics, University of Thessaly, GR-35100 Lamia, Greece

[3]Department of Computer Science and Biomedical Informatics, University of Thessaly, GR-35131 Lamia, Greece

[*]Corresponding Author. E-mail: gtsig@mail.ntua.gr

## Abstract

In this work we present a new class of degenerate solutions to the Dirac equation, corresponding to particles with variable mass, which usually occurs in the framework of plasma physics. An interesting property of these solutions is that, under certain conditions, they can describe self-consistent soliton-like states, where the particles are trapped by their own electromagnetic fields. In addition, the degenerate spinors have the property to remain unaltered under a wide variety of electromagnetic four-potentials and fields, which are calculated analytically. Thus, the localized self-consistent states described by the degenerate solutions are immune to a wide variety of electromagnetic perturbations of arbitrary amplitude. Furthermore, under certain conditions, the electromagnetic perturbations take particularly simple forms, e.g. a spatially constant electric field or a plane electromagnetic wave, facilitating the experimental verification of the theoretical results presented in this study.

## 1. Introduction

We consider the Dirac equation in the form

$$i\gamma^{\mu}\partial_{\mu}\Psi + a_{\mu}\gamma^{\mu}\Psi - m\Psi = 0 \tag{1}$$

where $\gamma^{\mu}$ are the four contravariant gamma matrices in the Dirac representation

$$\gamma^0 = \begin{pmatrix} \sigma^0 & 0 \\ 0 & -\sigma^0 \end{pmatrix}, \ \gamma^\mu = \begin{pmatrix} 0 & \sigma^\mu \\ -\sigma^\mu & 0 \end{pmatrix}, \ \mu = 1,2,3 \tag{2}$$

and $\sigma^\mu$ are the standard Pauli matrices given by the following expressions [1]

$$\sigma^0 = \begin{pmatrix} 1 & 0 \\ 0 & 1 \end{pmatrix} \quad \sigma^1 = \begin{pmatrix} 0 & 1 \\ 1 & 0 \end{pmatrix} \quad \sigma^2 = \begin{pmatrix} 0 & -i \\ i & 0 \end{pmatrix} \quad \sigma^3 = \begin{pmatrix} 1 & 0 \\ 0 & -1 \end{pmatrix}. \tag{3}$$

Here, $m$ is the mass of the particles and $a_\mu = qA_\mu$, where $q$ is the charge of the particles and $A_\mu$ the electromagnetic four-potential. Eq. (1) is expressed in natural units, where $\hbar = c = 1$.

In Theorem 5.4 in [2], which is also valid for systems of particles with variable mass, we have shown that a solution to the Dirac equation is degenerate, corresponding to a wide variety of electromagnetic four-potentials given by the formula

$$b_\mu = a_\mu + \eta_\mu s \tag{4}$$

if and only if satisfies the conditions $\Psi^\dagger \gamma \Psi = 0$ and $\Psi^T \gamma^2 \Psi \neq 0$. Here, $s$ is an arbitrary real function of the spatial coordinates and time and

$$\left(\eta_0, \eta_1, \eta_2, \eta_3\right) = \left(1, -\frac{\Psi^T \gamma^0 \gamma^1 \gamma^2 \Psi}{\Psi^T \gamma^2 \Psi}, -\frac{\Psi^T \gamma^0 \Psi}{\Psi^T \gamma^2 \Psi}, \frac{\Psi^T \gamma^0 \gamma^2 \gamma^3 \Psi}{\Psi^T \gamma^2 \Psi}\right) \tag{5}$$

The matrix $\gamma$ is defined as $\gamma = \gamma^0 + \gamma^0 \gamma^5$, where $\gamma^5 = i\gamma^0 \gamma^1 \gamma^2 \gamma^3$. In addition, $\Psi^T$ is the transpose of $\Psi$ and $\Psi^\dagger$ is the Hermitian conjugate of $\Psi$. It should also be noted that if $\Psi^T \gamma^2 \Psi = 0$, then $\Psi = (\psi, \psi)$ or $\Psi = (\psi, -\psi)$ where $\psi$ is a solution to the Weyl equation for massless particles with positive and negative helicity, respectively. Furthermore, in Theorem 3.1 in [2] we have shown that all solutions to the Weyl equations also correspond to an infinite number of electromagnetic four-potentials and fields.

In addition, in Remark 5.7 in [2] we have shown that the degenerate spinors have the following general form

$$\Psi = u \begin{pmatrix} \overline{w} \\ 1 \\ \overline{w} \\ 1 \end{pmatrix} + v \begin{pmatrix} 1 \\ -w \\ -1 \\ w \end{pmatrix} \tag{6}$$

where $u, v, w$ are arbitrary complex functions of the spatial coordinates and time and $\overline{w}$ is the complex conjugate of $w$.

## 2. General form of the degenerate solutions and the corresponding electromagnetic four-potentials

Using the ansatz given by Eq. (6) and requiring the degenerate spinors to satisfy the continuity condition $\partial_\mu j^\mu = 0$, where $j^\mu = \Psi^\dagger \gamma^0 \gamma^\mu \Psi$ is the probability four-current, we have found that all spinors of the form

$$\Psi = \begin{pmatrix} e^{i\varphi}\left(f(\xi) + g(\zeta)h(\xi)\right) \\ e^{i(\theta+\varphi)}\left(h(\xi) - g(\zeta)f(\xi)\right) \\ e^{i\varphi}\left(g(\zeta)h(\xi) - f(\xi)\right) \\ e^{i(\theta+\varphi)}\left(g(\zeta)f(\xi) + h(\xi)\right) \end{pmatrix} \tag{7}$$

are degenerate solutions to the Dirac equation for the following four-potentials

$$\begin{pmatrix} a_0 \\ a_1 \\ a_2 \\ a_3 \end{pmatrix} = \begin{pmatrix} s \\ -\dfrac{2s\cos(\theta)g(\zeta) + \dfrac{\left(g^2(\zeta)-1\right)\left(f(\xi)f'(\xi) - h(\xi)h'(\xi)\right)}{f^2(\xi)+h^2(\xi)}}{g^2(\zeta)+1} \\ -\dfrac{2s\sin(\theta)g(\zeta) + \dfrac{\tan(\theta)\left(g^2(\zeta)-1\right)\left(f(\xi)f'(\xi) - h(\xi)h'(\xi)\right)}{f^2(\xi)+h^2(\xi)}}{g^2(\zeta)+1} \\ \dfrac{s\left(1-g^2(\zeta)\right) + \dfrac{2\sec(\theta)g(\zeta)\left(f(\xi)f'(\xi) - h(\xi)h'(\xi)\right)}{f^2(\xi)+h^2(\xi)}}{g^2(\zeta)+1} \end{pmatrix} \tag{8}$$

Here, $\theta, \varphi$ are arbitrary real constants, $g(\zeta)$ is an arbitrary real function of $\zeta = z - t$ and $f(\xi), h(\xi)$ are arbitrary real functions of $\xi = y - x\tan(\theta)$.

The electric field $\mathbf{E}$ and magnetic field $\mathbf{B}$ corresponding to the four-potentials given by Eq. (8) can be easily calculated through the formulae [3]

$$\mathbf{E} = -\nabla U - \frac{\partial \mathbf{A}}{\partial t}, \; \mathbf{B} = \nabla \times \mathbf{A} \tag{9}$$

where $U = a_0/q$ is the electric scalar potential and $\mathbf{A} = -(1/q)\left(a_1\hat{\mathbf{x}} + a_2\hat{\mathbf{y}} + a_3\hat{\mathbf{z}}\right)$ is the magnetic vector potential. Here, $\hat{\mathbf{x}}$, $\hat{\mathbf{y}}$, $\hat{\mathbf{z}}$ are the unit vectors along the x, y, z axes respectively.

We can also calculate the electric charge $\rho$ and current $\mathbf{J}$ densities required to produce these electromagnetic fields using the following expressions [3]

$$\rho = -\frac{1}{4\pi}\left(\nabla^2 U + \frac{\partial}{\partial t}\left(\nabla \cdot \mathbf{A}\right)\right), \; \mathbf{J} = -\frac{1}{4\pi}\left(\nabla^2 \mathbf{A} - \frac{\partial^2 \mathbf{A}}{\partial t^2} - \nabla\left(\nabla \cdot \mathbf{A} + \frac{\partial U}{\partial t}\right)\right) \tag{10}$$

In addition, the mass corresponding to the degenerate spinors given by Eq. (7) can be calculated using the formulae provided in section 4 in [2]. It is found that

$$m = \frac{\sec(\theta)\left(h(\xi) f'(\xi) + f(\xi) h'(\xi)\right)}{f^2(\xi) + h^2(\xi)} \tag{11}$$

Obviously, these solutions describe systems of particles with variable mass, which usually occurs in the framework of plasma physics [4-11].

Furthermore, one can calculate the spin components of the systems of particles described by the degenerate solutions (7) using the following expressions [1]:

$$S_x = \frac{i}{2}\Psi^\dagger \gamma^2 \gamma^3 \Psi = 2\cos(\theta) g(\zeta)\left(h^2(\xi) - f^2(\xi)\right) \tag{12}$$

$$S_y = \frac{i}{2}\Psi^\dagger \gamma^3 \gamma^1 \Psi = 2\sin(\theta) g(\zeta)\left(h^2(\xi) - f^2(\xi)\right) \tag{13}$$

$$S_z = \frac{i}{2}\Psi^\dagger \gamma^1 \gamma^2 \Psi = \left(g^2(\zeta) - 1\right)\left(h^2(\xi) - f^2(\xi)\right) \tag{14}$$

The total spin of the particles is equal to

$$S^2 = S_x^2 + S_y^2 + S_z^2 = \left(g^2(\zeta) + 1\right)^2 \left(h^2(\xi) - f^2(\xi)\right)^2 \tag{15}$$

Consequently, the degenerate solutions (7) describe systems of particles with variable mass and variable spin, which also occur in plasma physics [12-20]. In addition, the above expressions indicate that the spin of the particles becomes identically equal to zero in the case that $h(\xi) = f(\xi)$.

Another important remark is that the probability density corresponding to the degenerate solutions (7) is equal to

$$|\Psi|^2 = \Psi^\dagger \Psi = 2\left(g^2(\zeta) + 1\right)\left(f^2(\xi) + h^2(\xi)\right) \tag{16}$$

Obviously, the degenerate solutions (7) can always become square integrable through an appropriate choice of the arbitrary functions $g(\zeta), f(\xi), h(\xi)$, e.g. if $g(\zeta), f(\xi), h(\xi)$ are Gaussian or hyperbolic secant functions of $\zeta, \xi$ respectively. In this case, the particles are localized around the line $y - \tan(\theta) x = 0$ on the x-y plane and around the point $z - t = 0$ along the z-axis. Here, it should be mentioned that localized degenerate solutions to the massless Dirac and Weyl equations have also been discussed in [21], where it has been shown that the localization occurs even in the absence of electromagnetic four-potentials and fields. In the present work the localization is extended to the massive Dirac equation describing systems of particles with variable mass. Furthermore, as we will show in the following section, the localization can still occur in the absence of electromagnetic four-potentials and fields in the case that that the arbitrary functions $h(\xi), f(\xi)$ are equal.

## 3. A special class of degenerate solutions corresponding to self-consistent states

Setting $h(\xi) = f(\xi)$ the four-potentials $(a_0, a_1, a_2, a_3)$ are substantially simplified taking the form

$$
\begin{pmatrix} a_0 \\ a_1 \\ a_2 \\ a_3 \end{pmatrix} = \begin{pmatrix} s \\ -\dfrac{2s\cos(\theta)g(\zeta)}{g^2(\zeta)+1} \\ -\dfrac{2s\sin(\theta)g(\zeta)}{g^2(\zeta)+1} \\ \dfrac{s\left(1-g^2(\zeta)\right)}{g^2(\zeta)+1} \end{pmatrix} \tag{17}
$$

In this case it can be shown that the external four-current $j_{ext} = (\rho, \mathbf{J})$ can be set equal to the Dirac four-current $j_{Dirac} = \left(\Psi^\dagger\Psi, \Psi^\dagger\gamma^0\gamma^1\Psi, \Psi^\dagger\gamma^0\gamma^2\Psi, \Psi^\dagger\gamma^0\gamma^3\Psi\right)$ multiplied by the charge of the particles $q$, through an appropriate choice of the arbitrary function $s$. Indeed, if

$$
s = \omega(\xi)\left(g^2(\zeta)+1\right) \tag{18}
$$

where $\omega(\xi)$ is any solution of the differential equation

$$
\omega''(\xi) = -16\pi q\cos^2(\theta)f^2(\xi) \tag{19}
$$

then the external four-current $j_{ext}$ becomes equal to the Dirac four-current $j_{Dirac}$ multiplied by the charge of the particles. This practically means that the particles are localized around the line $y - \tan(\theta)x = 0$ on the x-y plane and around the point $z - t = 0$ along the z-axis through the electromagnetic fields produced by their own charge and current densities, without the need for external electromagnetic fields.

For example, setting $f(\xi) = A\,\mathrm{sech}(k\xi)$, where $A, k$ are arbitrary real positive constants, Eq. (19) implies that the choice

$$\omega(\xi) = -\frac{16\pi A^2 q \cos^2(\theta) \ln(\cosh(k\xi))}{k^2} + c_2 \xi + c_1 \tag{20}$$

where $c_1, c_2$ are arbitrary real constants, produces a self-consistent localized state, where the probability density is given by the formula

$$|\Psi|^2 = 4A^2 \left( g^2(\zeta) + 1 \right) \mathrm{sech}^2(k\xi) \tag{21}$$

A plot of the probability density on the x-y plane as given by the above formula in the case that $\theta = \pi/4$ is given in figure 1. The localization of the particles along the $y = x$ line is evident.

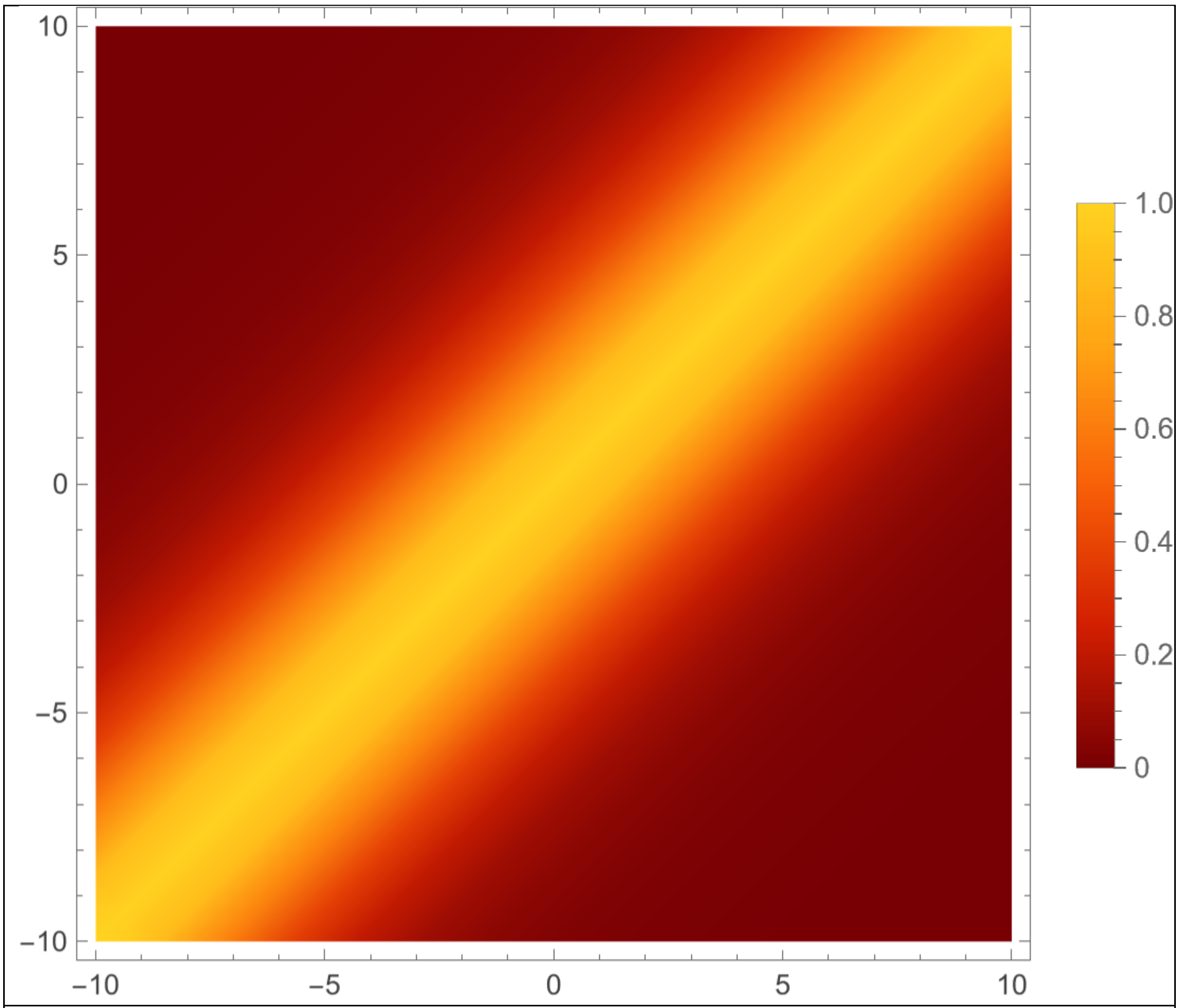

**Figure 1**: Probability density on the x-y plane as given by Eq. (21) in the case that $\theta = \pi/4$.

Obviously, since the spinor describing this state is degenerate, it will not be altered if any of the electromagnetic fields corresponding to the four-potentials (17) is applied to the system of particles. Thus, the localization of the particles is robust against a wide variety of electromagnetic perturbations of arbitrary amplitude. Here, it should be mentioned that localized self-consistent soliton-like states robust against small perturbations have already been reported in the literature [22-32]. However, to the best of our knowledge, this is the first time showing that the localized states are robust to electromagnetic perturbations of arbitrary amplitude.

Furthermore, supposing that the function $g(\zeta)$ is constant, e.g. $g(\zeta)=1$, the electromagnetic fields described by the four-potentials (17) can take particularly simple forms. For example, in the case that the arbitrary function $s$ depends only on time, the magnetic field becomes zero, while the electric field takes the simple form

$$\mathbf{E}(t) = -\cos(\theta)s'(t)\hat{\mathbf{x}} - \sin(\theta)s'(t)\hat{\mathbf{y}} \tag{22}$$

Thus, the state of the particles will not be affected if a spatially constant electric field with arbitrary amplitude and time dependence is applied along the direction $y = \tan(\theta)x$. Furthermore, setting

$$\begin{aligned} s &= E_1\left(x\sin(\theta) - y\cos(\theta)\right)\cos\left(\delta_1 + \kappa\left(-t + x\cos(\theta) + y\sin(\theta)\right)\right) \\ &+ E_2 z\cos\left(\delta_2 + \kappa\left(-t + x\cos(\theta) + y\sin(\theta)\right)\right) \end{aligned} \tag{23}$$

where $E_1, E_2, \delta_1, \delta_2, \kappa$ are arbitrary real constants, the corresponding electric and magnetic fields take the form

$$\begin{aligned} \mathbf{E} &= -E_1\sin(\theta)\cos\left(\delta_1 + \kappa\left(-t + x\cos(\theta) + y\sin(\theta)\right)\right)\hat{\mathbf{x}} \\ &+ E_1\cos(\theta)\cos\left(\delta_1 + \kappa\left(-t + x\cos(\theta) + y\sin(\theta)\right)\right)\hat{\mathbf{y}} \\ &+ E_2\cos\left(\delta_2 + \kappa\left(-t + x\cos(\theta) + y\sin(\theta)\right)\right)\hat{\mathbf{z}} \end{aligned} \tag{24}$$

and

$$\begin{aligned} \mathbf{B} &= -E_2\sin(\theta)\cos\left(\delta_2 + \kappa\left(-t + x\cos(\theta) + y\sin(\theta)\right)\right)\hat{\mathbf{x}} \\ &+ E_2\cos(\theta)\cos\left(\delta_2 + \kappa\left(-t + x\cos(\theta) + y\sin(\theta)\right)\right)\hat{\mathbf{y}} \\ &+ E_1\cos\left(\delta_1 + \kappa\left(-t + x\cos(\theta) + y\sin(\theta)\right)\right)\hat{\mathbf{z}} \end{aligned} \tag{25}$$

describing a plane electromagnetic wave of arbitrary amplitude and polarization, propagating along the direction $y = \tan(\theta)x$, as it can be deduced from the Poynting vector

$$\mathbf{S} = \frac{1}{4\pi}\mathbf{E}\times\mathbf{B} = \frac{\Lambda}{4\pi}\left(\cos(\theta)\hat{\mathbf{x}} + \sin(\theta)\hat{\mathbf{y}}\right) \tag{26}$$

where

$$\begin{aligned}\Lambda = {} & E_1^2 \cos^2\left(\delta_1 + \kappa\left(-t + x\cos(\theta) + y\sin(\theta)\right)\right) \\ & + E_2^2 \cos^2\left(\delta_2 + \kappa\left(-t + x\cos(\theta) + y\sin(\theta)\right)\right)\end{aligned} \tag{27}$$

Consequently, the state of the particles will not be affected in the presence of a plane electromagnetic wave, e.g. a laser beam, of arbitrary amplitude and polarization, propagating along the direction $y = \tan(\theta) x$.

Finally, it should be mentioned that setting $s = 0$ in Eq. (17) the four-potentials $(a_0, a_1, a_2, a_3)$ become equal to zero, implying that the localized states can exist even in the absence of electromagnetic four-potentials and fields. This result can be regarded as an extension of our previous work [21], where we have shown that localized states in the absence of electromagnetic four-potentials and fields can occur in the framework of the massless Dirac and Weyl equations.

## 4. Conclusions

In conclusion, we have provided degenerate solutions to the Dirac equations for systems of particles with variable mass, which can be used to describe localized self-consistent states in plasma. Furthermore, we have shown that these solutions are robust to a wide variety of electromagnetic perturbations of arbitrary amplitude, including spatially constant electric fields and electromagnetic waves. We have also shown that the localized states can exist even in the absence of electromagnetic four-potentials and fields.